\documentclass[twocolumn]{aastex701}
\shorttitle{DESI DR1 Quasars in Roman Grism Spectra}
\shortauthors{Wu et al.}

\usepackage{graphics, natbib, color, subfigure, amsmath, amssymb, soul, enumitem, verbatim, hyperref}

\usepackage{xspace}
\newcommand{\hbeta}{H$\beta$\xspace}
\newcommand{\halpha}{H$\alpha$\xspace}
\newcommand{\hgamma}{H$\gamma$\xspace}
\newcommand{\pabeta}{Pa$\beta$\xspace}
\newcommand{\pagamma}{Pa$\gamma$\xspace}
\newcommand{\padelta}{Pa$\delta$\xspace}
\newcommand{\CIV}{\ion{C}{4}\xspace}
\newcommand{\CIII}{\ion{C}{3}]\xspace}
\newcommand{\OIII}{[\ion{O}{3}]\xspace}
\newcommand{\MgII}{\ion{Mg}{2}\xspace}
\newcommand{\FeII}{\ion{Fe}{2}\xspace}
\newcommand{\SiIV}{\ion{Si}{4}\xspace}

\def\kms{\textit{$\rm km\,s^{-1}$}}

\def\Lbol{\textit{$L_{\rm bol}$}}

\def\Mbh{\textit{$M_{\rm BH}$}}
\def\msun{\textit{$M_{\odot}$}}
\def\LLEdd{\textit{$L/L_{\rm Edd}$}}

\def\zsys{\textit{$z_{\rm sys}$}}

\begin{document}

\title{Near-IR spectroscopy for DESI quasars from Roman first-look grism data}

\author[0000-0003-4202-1232]{Qiaoya Wu}
\email{qiaoyaw2@illinois.edu}
\affiliation{Department of Astronomy, University of Illinois Urbana-Champaign, Urbana, IL 61801, USA}

\author[0000-0003-1659-7035]{Yue Shen}
\email{shenyue@illinois.edu}
\affiliation{Department of Astronomy, University of Illinois Urbana-Champaign, Urbana, IL 61801, USA}
\affiliation{National Center for Supercomputing Applications, University of Illinois at Urbana-Champaign, Urbana, IL 61801, USA}

\author[0000-0001-5105-2837]{Ming-Yang Zhuang}
\email{mingyang@illinois.edu}
\affiliation{Department of Astronomy, University of Illinois Urbana-Champaign, Urbana, IL 61801, USA}

\author[0000-0003-0230-6436]{Zhiwei Pan}
\email{zhiweip@illinois.edu}
\affiliation{Department of Astronomy, University of Illinois Urbana-Champaign, Urbana, IL 61801, USA}

\author[]{Jason Reeves}
\email{jreeves4@illinois.edu}
\affiliation{Department of Astronomy, University of Illinois Urbana-Champaign, Urbana, IL 61801, USA}


\begin{abstract}
We present 1.0--1.9\,\micron\ slitless grism spectra of 715 DESI DR1 quasars observed during commissioning of the Nancy Grace Roman Space Telescope. The DESI and Roman spectra cover broad rest-frame wavelengths for these quasars, allowing comparisons of their rest UV/optical/NIR emission line properties. 
The Roman spectra reach a median continuum signal-to-noise ratio of 5 per pixel, and we select 446 quasars at $0.08\lesssim z\lesssim4.57$ with good spectral quality and at least one emission-line feature.
Roman \OIII\ and \halpha lines confirm the systemic redshifts from the DESI DR1 quasar catalog (Wu \& Shen 2026) out to $z\approx2.8$, with 79\% of 340 quasars agreeing within 500~\kms\ and 95\% within 1000~\kms.
Using the sample with both \CIV and \hbeta coverage in DESI and Roman spectra, respectively, we show that the Eigenvector~1 (EV1) sequence established for low-redshift quasars is also present at $z\sim2$. In addition, quasars with larger \CIV blueshifts show significantly higher optical \FeII/\hbeta ratios, an EV1 trend linked to the Eddington ratio. 
Single-epoch virial black-hole masses based on UV and optical broad lines agree overall, though individual objects can show significant scatter.
We also illustrate that Roman grism observations at different position angles can sample distinct regions of spatially resolved quasar hosts, offering a potential probe of extended host galaxy emission beyond the local universe.
This pilot study demonstrates the great potential of Roman grism spectroscopy combined with optical spectra from ground-based large quasar surveys, providing a way to increase the size of optical–NIR spectroscopic quasar samples by orders of magnitude with the upcoming Roman surveys.
\end{abstract}

\keywords{Quasars --- Active galactic nuclei --- Infrared spectroscopy --- Surveys}

\section{Introduction}\label{sec:intro}

The Nancy Grace Roman Space Telescope (Roman) will open a new era of wide-field near-infrared surveys with the sensitivity and angular resolution of space-based observations \citep{Akeson+2019_WFIRST_Roman, Wang_etal_2022_Roman}. Its Wide Field Instrument (WFI) combines imaging and slitless spectroscopy over a 0.28~deg$^2$ field of view. The WFI grism covers 1.0--1.93~\micron\ at a resolving power of $R\approx475$--900, obtaining spectra of sources throughout the field in a single exposure. The planned High Latitude Wide Area Survey (HLWAS) will use this capability to obtain spectra of millions of galaxies and quasars \citep{Wang_etal_2022_Roman}, supporting statistical studies of galaxy evolution and black hole (BH) growth across cosmic time. 
Specifically, Roman spectroscopy will measure rest-frame optical emission lines in galaxies at cosmic noon, offering opportunities to identify active galactic nuclei (AGNs) and characterize their properties. 
The overlaps between Roman near-infrared spectra and existing optical spectroscopic surveys will also extend the wavelength coverage of known quasars, providing additional emission-line diagnostics without requiring individual target selection.

Ground-based near-infrared spectroscopy has enabled direct comparisons of rest-frame UV and optical emission lines in quasars at cosmic noon. 
Early observations of a few dozen luminous quasars at $z\gtrsim2$ found substantial discrepancies between BH masses based on \CIV and \hbeta \citep{Shemmer+2004_NIR_AGN, Netzer+2007}. 
Using 60 Sloan Digital Sky Survey (SDSS) quasars at $1.5\lesssim z\lesssim2.2$, \citet{Shen&Liu2012} found that \MgII\ widths correlate well with Balmer-line widths, whereas \CIV widths do not. 
Rest-frame optical spectra also offer more reliable systemic redshifts and probe the optical Eigenvector 1 (EV1) sequence. 
Using 74 luminous quasars at $1.5<z<3.5$, \citet{Shen2016_Hb_OIII} showed that the anticorrelation between \OIII\ and optical \FeII\ strengths observed at low redshift persists at higher redshift. 
The Gemini Near Infrared Spectrograph--Distant Quasar Survey (GNIRS-DQS) extended these comparisons to 260 SDSS quasars and used reliable \OIII\ measurements to calibrate \CIV-based redshift corrections \citep{Matthews+2021_GNIRS, Matthews+2023_GNIRS}. More recently, Euclid has demonstrated the potential of space-based slitless spectroscopy for extending UV-to-optical quasar studies beyond the atmospheric limitations of ground-based observations, with spectra of 5,387 quasars in its Quick Data Release \citep{Euclid_QDR_quasar2}.
These multi-wavelength samples have also extended studies of the optical EV1 sequence to higher redshifts. The anticorrelation between \OIII\ strength and relative \FeII\ emission ($R_{\rm Fe}$) persists at high redshift \citep{Boroson&Green1992, Shen2016_Hb_OIII}, while the distribution of \CIV blueshifts across the EV1 plane, defined primarily by broad \hbeta width and $R_{\rm Fe}$, varies with luminosity \citep{Sulentic_etal_2000, Shen&Ho2014, Sulentic+2007_CIV, Sulentic+2017_EV1}. These results highlight the connections between UV outflow signatures and optical emission-line properties.

The Dark Energy Spectroscopic Instrument (DESI) survey \citep{Levi_etal_2013_DESI, DESI_EDR, DESI_DR1_2025} offers the largest optical spectroscopic quasar sample for this purpose. DESI Data Release 1 (DR1) includes approximately 1.7 million spectroscopically confirmed quasars \citep{Chaussidon_etal_2023_DESI, Alexander_etal_2023}, with uniform emission-line measurements and derived quasar properties available from the DR1 quasar catalog \citep[DR1Q;][]{Wu&Shen_2026_DESI_DR1Q}. 
DESI spectra cover approximately 3600--9824~\AA, capturing major rest-frame UV and optical emission lines over a broad redshift range. Roman grism spectroscopy will extend this coverage into the near-infrared, making rest-frame optical lines such as \halpha, \hbeta and \OIII accessible at higher redshifts \citep{Wang_etal_2022_Roman}. 
Combining both surveys allows us to compare UV and optical emission-line properties and BH mass estimates in the same quasars \citep[e.g.,][]{Shen&Liu2012}, and to examine how the optical EV1 sequence \citep{Boroson&Green1992, Shen&Ho2014} relates to UV outflows \citep{Sulentic+2017_EV1}.

Roman launched on 2026 August 30 and entered science commissioning in October 2026 \citep{Chatur+2026_Roman}. During commissioning, the WFI obtained grism observations of several extragalactic fields, including the North Ecliptic Pole and COSMOS. The Roman data archive opened on 2026 December 8, making commissioning observations publicly available through the Mikulski Archive for Space Telescopes (MAST). Although these observations were primarily intended for instrument characterization and calibration, they offer an early opportunity to test Roman slitless spectroscopy on sources with existing optical measurements. Recent studies have already demonstrated the scientific potential of these data, including emission-line redshift measurements for thousands of galaxies and AGNs \citep{Zhu_etal_2026_RomanXYZ}.
In this paper, we use publicly available Roman commissioning grism exposures to construct a sample of DESI quasars with near-infrared slitless spectra. We describe the sample selection in Section~\ref{sec:data} and the extraction, coaddition, quality assessment, and fitting of the Roman spectra in Section~\ref{sec:method}.
In Section~\ref{sec:results}, we compare Roman and DESI redshifts, examine how optical emission-line properties vary with \CIV blueshift, compare single-epoch BH mass estimates from the two surveys, and assess host-galaxy contributions to the Roman spectra.
We discuss the implications for future Roman grism surveys in Section~\ref{sec:discussion} and summarize our findings in Section~\ref{sec:summary}. 
Throughout this work, we adopt the DESI DR1Q systemic redshifts \zsys\ as the fiducial quasar redshifts \citep{Wu&Shen_2026_DESI_DR1Q} and assume a flat $\Lambda$CDM cosmology with $\Omega_\Lambda=0.7$, $\Omega_{\rm m}=0.3$ and $H_0=70\,{\rm km\,s^{-1}\,Mpc^{-1}}$. 

\section{Data}\label{sec:data}

\subsection{DESI quasar sample}

We draw our parent sample from the DESI DR1 quasar catalog \citep[DR1Q;][]{Wu&Shen_2026_DESI_DR1Q}, which contains 1,774,723 spectra of 1,717,774 distinct DESI targets. 
The spectra cover 3600--9824~\AA\ at a wavelength-dependent resolving power of $R\simeq2000$--$5200$ \citep{Guy_etal_2023}. 
For targets with multiple spectra, we retain the spectrum with the highest continuum signal-to-noise ratio (S/N). 
During cross-matching with the Roman grism observations (Section~\ref{sec:xmatch}), we find 23 quasars listed under multiple \texttt{TARGETID}s, based on their close angular separations ($<1$\arcsec) and similar redshifts. We count each as a single quasar and adopt the \texttt{TARGETID} with the highest continuum S/N.
We adopt the DR1Q systemic redshifts (\zsys; \texttt{Z\_SYS}) as the reference for comparison with Roman redshift measurements. These redshifts account for the average velocity shifts of individual emission lines and improve upon the original DESI pipeline estimates, particularly for quasars at $z>1.5$ \citep{Wu&Shen_2026_DESI_DR1Q}. DR1Q also contains uniform measurements of the quasar continuum and broad and narrow emission lines, from which we adopt the bolometric luminosity (\Lbol), single-epoch BH mass (\Mbh), and Eddington ratio (\LLEdd). Bolometric luminosities are estimated by applying corrections of 9.26, 5.15, and 3.81 to $\lambda L_\lambda$ at 5100, 3000, and 1350~\AA, respectively \citep{Richards_etal_2006, Shen_etal_2011}. Single-epoch virial BH masses are estimated from the widths of broad \hbeta, \MgII, or \CIV with the corresponding continuum luminosity \citep{Vestergaard+Peterson2006, Shen_etal_2011, Wu&Shen2022}.

\subsection{Roman WFI grism observations}\label{sec:roman_obs}

The WFI focal plane consists of 18 detectors with a pixel scale of 0.11\arcsec~pixel$^{-1}$\footnote{\url{https://roman-docs.stsci.edu/roman-instruments/the-wide-field-instrument/description-of-the-wfi}}. In slitless grism mode, the first-order spectrum of each source spans roughly 900 pixels across the 1.0--1.93~\micron\ bandpass, with a dispersion of approximately 10~\AA\,pixel$^{-1}$. 
The long spectral traces make contamination from neighboring sources common and can truncate the wavelength coverage of objects near detector edges.

We retrieved all public Level~2 WFI grism exposures available from MAST as of 2026 December 16. The initial sample comprises 781 exposures from 14 commissioning programs, obtained between 2026 September 15 and December 15. The Roman calibration pipeline \texttt{romancal}\footnote{\url{https://roman-pipeline.readthedocs.io/}} processes the nondestructive detector reads, applies detector-level corrections, flags saturated pixels, and fits the count-rate ramps to produce calibrated images \citep{romancal}. Our spectral extraction and flux calibration procedures are described in Section~\ref{sec:extraction}.

Because telescope pointing and optical performance evolved during commissioning, we applied additional quality cuts to obtain a more uniform spectroscopic dataset. 
We required that (1) all detector-level calibration steps were complete for all 18 detectors, (2) observations used fine guiding in spectroscopy mode, (3) exposures were obtained after the final focus adjustment on 2026 October 12 and outside the November 1--5 thermal characterization period, and (4) no engineering-quality or data-truncation flags were present. These cuts exclude observations with unstable pointing, degraded image quality, or incomplete calibration\footnote{\url{https://roman-docs.stsci.edu/roman-news-hub/roman-commissioning-datasets/commissioning-data-considerations}}. 
The final sample contains 654 exposures from 10 programs, totaling 54.8~hr (Table~\ref{tab:grism_selection}).

\begin{deluxetable*}{lrrrr}[!t]
\tablecaption{Selection of Roman WFI grism exposures and DESI DR1Q quasars\label{tab:grism_selection}}
\tablehead{\colhead{Sample} & \colhead{Programs} & \colhead{Exposures} & \colhead{Time (hr)} & \colhead{Quasars}}
\startdata
All public Level~2 exposures & 14 & 781 & 60.01 & \nodata \\
Spectroscopic fine guiding & 11 & 657 & 54.99 & \nodata \\
Final focus, excluding thermal test & 10 & 654 & 54.84 & \nodata \\
Calibration and engineering checks & 10 & 654 & 54.84 & \nodata \\
\hline
DR1Q quasar position within a detector footprint & 6 & 244 & 18.41 & 759 \\
DR1Q quasar with $>10\%$ grism wavelength coverage & 6 & 246 & 18.74 & 805 \\
Spectral coverage and a Roman imaging counterpart & 6 & 237 & 17.24 & 717 \\
Coadded spectra after artifact rejection & 6 & 237 & 17.24 & 715
\enddata
\tablecomments{The first four rows show cumulative quality cuts. We required a guide mode of \texttt{WSM} or \texttt{WSM-TRACK} and at least one guide star ID without the placeholder prefix \texttt{PGS}. All guided exposures were obtained after the final focus adjustment. The first two rows below the horizontal line compare the positional and spectral trace matches. The third row applies the imaging counterpart requirement to the trace-selected sample (Section~\ref{sec:xmatch}). The last row excludes two quasars whose individual spectra all show sawtooth artifacts (Section~\ref{sec:extraction}). Each exposure is counted once across all detectors and each quasar once across all exposures.}
\end{deluxetable*}

\subsection{Cross-match}\label{sec:xmatch}

\begin{deluxetable}{ccccccc}
\tabletypesize{\footnotesize}
\tablecaption{Selection of DESI DR1Q quasars by Roman grism field\label{tab:sample}}
\tablewidth{\columnwidth}
\setlength{\tabcolsep}{4pt}
\tablehead{\colhead{Field} & \colhead{Exposures} &  \colhead{$N_{\rm fp}$} & \colhead{$N_{\rm spec}$} & \colhead{$N_{\rm img}$} & \colhead{$N_{\rm coadd}$} & \colhead{$N_{\rm selected}$}}
\startdata
NEP    & 152 & 505 & 531 & 480 & 478 & 308 \\
COSMOS &  72 & 191 & 207 & 205 & 205 & 121 \\
Other  &  13 & 63 &  67 &  32 &  32 &  17 \\
\hline
Total  & 237 & 759 & 805 & 717 & 715 & 446
\enddata
\tablecomments{$N_{\rm fp}$ counts quasars within the detector footprints. $N_{\rm spec}$ counts quasars with more than 10\% wavelength coverage on one detector in at least one exposure. $N_{\rm img}$ counts quasars with both spectral coverage and a Roman imaging counterpart. $N_{\rm coadd}$ counts quasars with a coadded spectrum after rejecting sawtooth artifacts (Section~\ref{sec:extraction}). $N_{\rm selected}$ counts quasars satisfying the spectral quality criteria in Section~\ref{sec:quality}. }
\end{deluxetable}

We first matched the DR1Q positions to the detector footprints recorded in the archive metadata for all 654 selected exposures. This positional match yielded 759 distinct quasars in 244 exposures.

\begin{figure}
\centering
\includegraphics[width=\columnwidth]{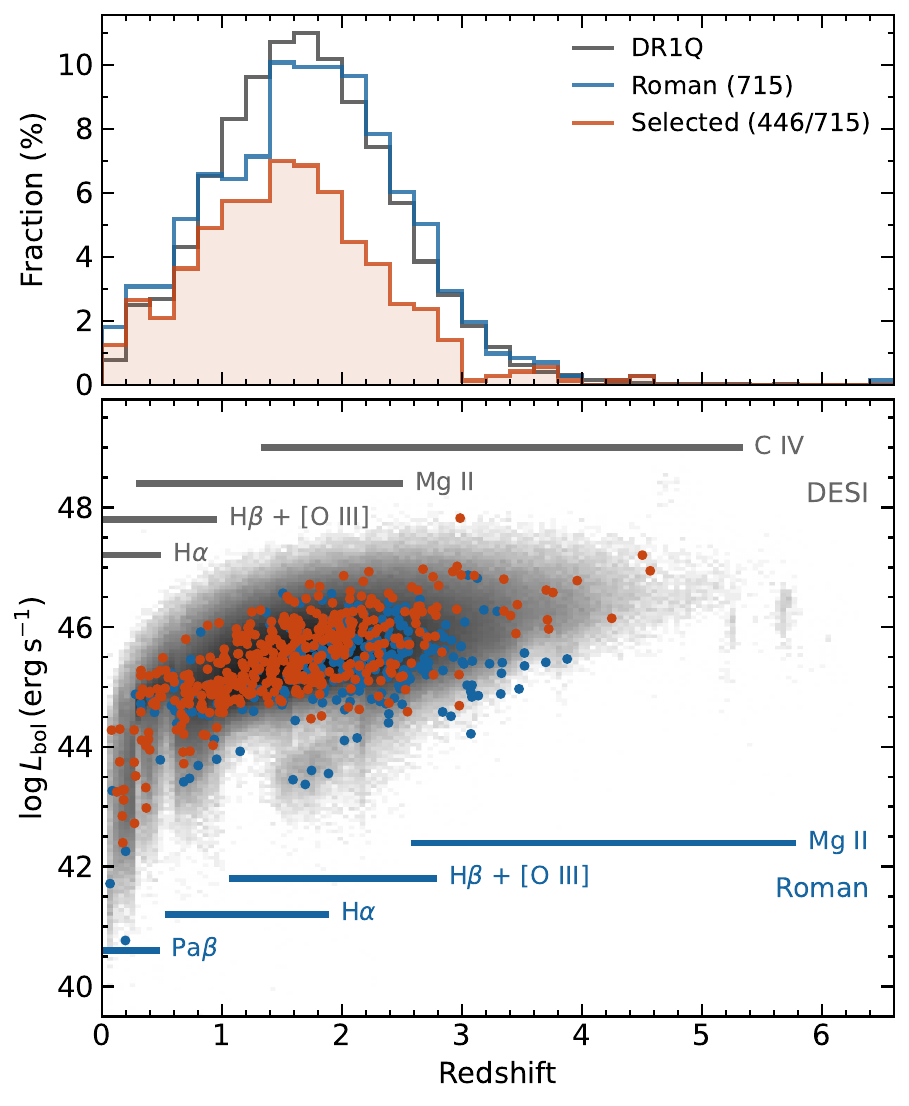}
\caption{Top: Redshift distributions of all DESI DR1 quasars (gray), the 715 quasars with coadded Roman grism spectra (blue), and the 446 quasars in the selected quality sample (orange; Section~\ref{sec:quality}). The selected histogram is normalized to the 715 Roman quasars.
Bottom: Redshift and bolometric luminosity distributions of DESI DR1 quasars with Roman grism spectra. Horizontal bars indicate the redshift ranges over which the labeled emission lines fall within DESI spectral coverage (gray) and the Roman grism bandpass (blue).}
\label{fig:sample}
\end{figure}

The grism displaces the first-order spectrum from the undispersed source position. A quasar outside a detector footprint can therefore have a spectrum on the detector, while one just inside the footprint may have little wavelength coverage. 
For each exposure, we considered all DR1Q quasars within $0.18^\circ$ of any detector center and predicted their first-order traces on all 18 detectors (Section~\ref{sec:extraction}). For each quasar in each exposure, we selected the detector with the largest wavelength coverage and required that it record more than 10\% of the grism bandpass. This criterion added 50 quasars outside the detector footprints and excluded four with insufficient coverage, yielding 805 quasars in 246 exposures. 
We then searched the Roman Level~4 source catalogs derived from coadded WFI images \citep{Roman_RDox}. In each catalog, we identified the nearest source within 0.5\arcsec\ of each DESI position. We used imaging obtained after the final focus adjustment and outside the thermal characterization period (Section~\ref{sec:roman_obs}), giving priority to F146, followed by F158 and F129. Because incomplete imaging coverage can leave contamination from neighboring spectra undetected, we excluded the 88 quasars without a cataloged counterpart (Table~\ref{tab:grism_selection}). 
The cross-matched sample comprises 717 quasars in 237 exposures and spans $0.07\lesssim z\lesssim6.56$ (Table~\ref{tab:sample}). Two of these are later excluded because all of their individual spectra show sawtooth artifacts (Section~\ref{sec:extraction}), leaving 715 quasars with coadded spectra. Figure~\ref{fig:sample} shows their redshift and bolometric luminosity distributions.

Most of these exposures are concentrated in the North Ecliptic Pole (NEP) and COSMOS regions. 
Of the 237 exposures, 152 cover the NEP region and were obtained to map the grism traces and characterize the point-spread function and relative flux response (PID~1012), test grism operations (PID~1033), and monitor the effects of ice accumulation on the spectroscopic response (PID~1042). 
Another 72 exposures cover COSMOS, providing a preview of the Deep tier of the HLWAS (PID~1091). 
The remaining 13 exposures include 10 near $(\mathrm{RA},\mathrm{Dec})=(140.3^\circ,+81.7^\circ)$ for absolute flux calibration and spectrophotometric stability measurements (PID~1013), and three near $(228.8^\circ,+39.5^\circ)$ for stray-light characterization (PID~1022).

\section{Method}\label{sec:method}

\subsection{Reduction of the Roman grism spectra}\label{sec:extraction}

\begin{figure*}
\centering
\includegraphics[width=\linewidth]{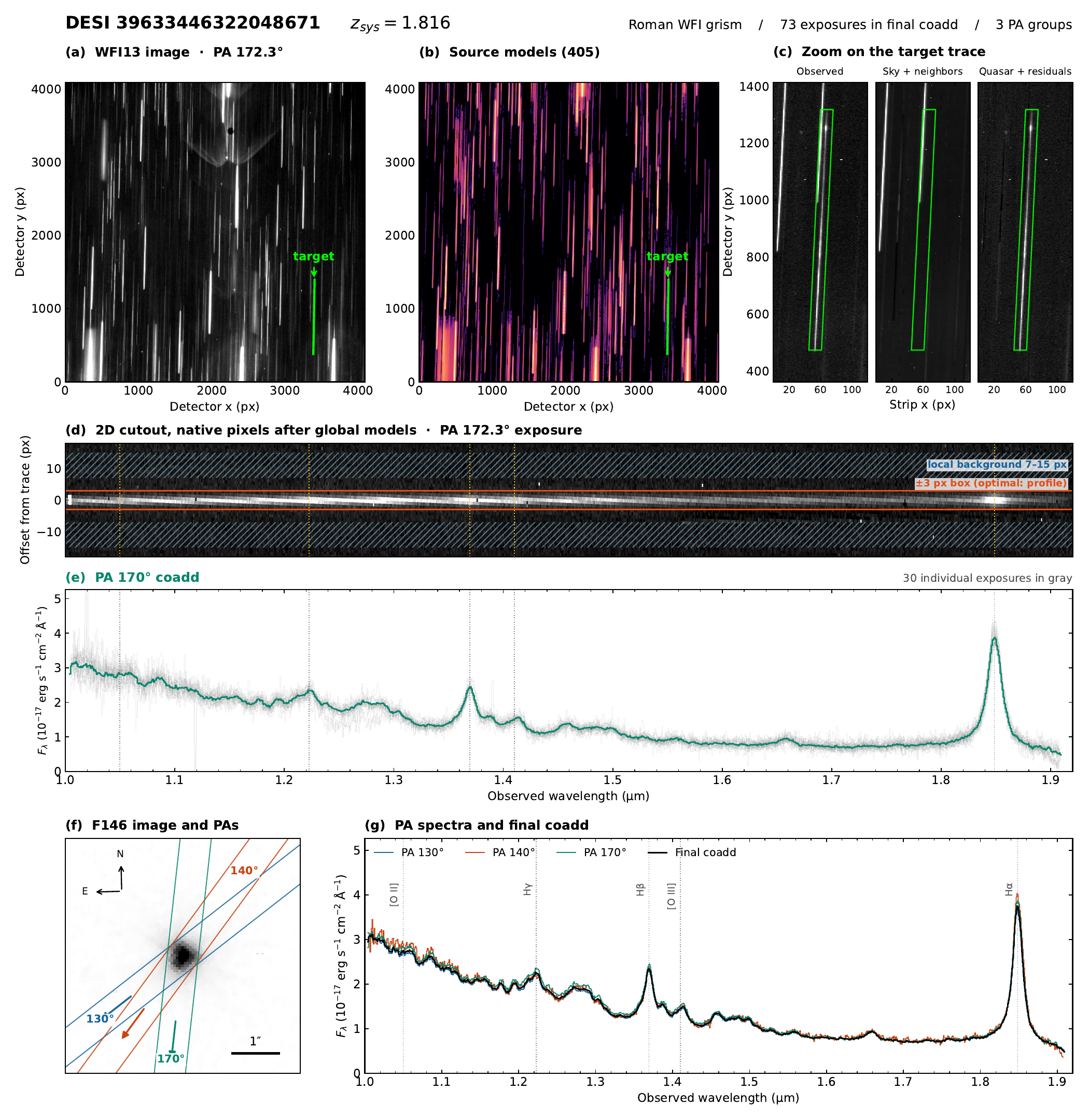}
\caption{Roman grism reduction for DESI~39633446322048671 at $z_{\rm sys}=1.816$.
(a) Calibrated WFI13 image at $\mathrm{PA}=172.3^\circ$ and (b) the combined model of 405 neighboring sources. Green marks the predicted quasar trace.
(c) From left to right, the observed image, the sky and neighboring-source model, and the quasar spectrum with residuals after model subtraction. We exclude the quasar from the model. Green boxes mark its predicted trace.
(d) Two-dimensional spectrum after model subtraction and before local background subtraction. Orange lines mark the box aperture, and blue hatching marks the background regions.
(e) The 30 individual spectra in the $170^\circ$ group (gray) and their coadd (green), on the same wavelength scale as panel~(d).
(f) Roman F146 image with the dispersion directions for the three PA groups.
(g) Spectra at each PA and the final coadd (black) with its $1\sigma$ uncertainty (gray). In total, 73 of 76 exposures contribute to the final spectrum. Dotted lines mark the expected emission-line wavelengths at the DESI systemic redshift.}
\label{fig:extraction}
\end{figure*}

In slitless spectroscopy, the sky position of a source determines both the location of its spectrum on the detector and the wavelength assigned to each pixel along the trace. 
The dispersion, throughput, and spectral resolution of the Roman grism were characterized in ground tests \citep{Gong_etal_2020_grism, Bray_etal_2024_grism}.
Following the approach used in HST grism surveys \citep[e.g.,][]{Kummel+2009_slitless_aXe, Brammer+2019_Grizli}, we use Roman imaging catalogs to predict the spectral traces of quasars and neighboring sources in each exposure. We then extract the quasar spectra along their predicted traces and identify regions contaminated by overlapping spectra from nearby sources. 
The overlap between spectra changes with telescope orientation, allowing us to recover wavelengths contaminated at one position angle (PA) from observations at another.  
Figure~\ref{fig:extraction} illustrates the main steps of our extraction procedure.

\emph{Trace and wavelength calibration.}\quad
We use the in-flight optical model of the Roman Science Support Center's Grism/prism Data Processing System (GDPS)\footnote{\url{https://github.com/RomanSpaceTelescope/GDPS_optical_model}} to predict the first-order trace and wavelength solution of each source \citep{Roman_GDPS_optical_model}. We refine the trace positions on each detector using point sources brighter than 19~AB~mag. We apply the median cross-dispersion offset when at least three stars yield reliable measurements, and the robust dispersion of their offsets is below 1.5~pixels.
We measure offsets along the dispersion direction from the blue and red edges of the stellar spectra. For each exposure, we take the median of the offsets measured on at least three detectors, each with at least three stars. We obtain offsets for 234 of the 237 exposures and adopt the median offset of the corresponding program for the remaining three. This procedure registers the spectra independently of the DESI redshifts. The absolute wavelength zero point remains uncertain by approximately 10\,\AA.

\emph{Sky and neighboring sources.}\quad
On each detector, we fit a scaled master sky image, a constant background, and a smoothly varying residual estimated in $128\times128$~pixel regions. We mask the predicted traces when fitting the sky and alternate between fitting the sky and modeling the first-order spectra of neighboring sources for three iterations (Figure~\ref{fig:extraction}a--c). We model sources brighter than 20.5~AB~mag across the detector and extend the limit to 22.5~AB~mag near the quasar traces. To avoid subtracting quasar light, we exclude the quasars and pixels within four pixels of their traces from the source fits. We leave closely overlapping spectra for the contamination checks described below.

\emph{Spectral extraction.}\quad
After subtracting the sky and source models, we extract a two-dimensional spectrum extending 15~pixels on either side of the quasar trace (Figure~\ref{fig:extraction}d). We estimate the residual background from the $3\sigma$-clipped median of pixels 7--15~pixels from the trace on both sides, masking bad pixels and predicted neighboring spectra. We use a window of $\pm50$ detector rows along the trace and expand it when fewer than 100 usable pixels remain.
We extract two one-dimensional spectra from each exposure. For optimal extraction \citep{Horne1986}, we fit a Gaussian to the median spatial profile measured in one-pixel bins across the trace. When the profile has $\mathrm{S/N}<10$ or the fitted centroid or width is inconsistent with the stellar traces, we fix the centroid to the predicted trace and adopt the wavelength-dependent width measured from field stars. We also sum the flux within $\pm3$~pixels of the adopted centroid. 
We use the optimal extraction for the 344 unresolved quasars and the box extraction for the 373 sources classified as extended in the Roman imaging, for which a single Gaussian can miss host-galaxy light. We convert count rates to $f_\lambda$ using the local dispersion and the detector-specific GDPS sensitivity curve.

\emph{Contamination.}\quad
At each wavelength, we flag a measurement if the predicted spectra of bright neighbors or other spectral orders cover more than 20\% of the pixels in the aperture used to assess overlap. Its half-width is twice the Gaussian profile width, with a minimum of two pixels. We also compare the background in four strips, two on either side of the trace. We flag wavelengths where the background is poorly constrained or where significant spatial variations could contribute more than 25\% of the measured box flux.

\emph{Coaddition.}\quad
We linearly interpolate the 21,304 individual spectra of the 717 quasars onto a common wavelength grid with a spacing of 9.1\,\AA, approximately one detector pixel. We group exposures by the PA of the WFI $+Y$ axis rounded to the nearest $10^\circ$.
Before coaddition, we reject the 2.1\% of individual spectra that exhibit sawtooth artifacts, characterized by nearly periodic flux jumps followed by gradual recovery, leaving 20,858 spectra of 715 quasars.
Because dithered exposures can share contamination from the same neighbor, we compute a median spectrum for each combination of PA and detector. We construct a reference spectrum from the median of these group spectra, using only unflagged measurements when at least two groups provide them. We test individual spectra for deviations from this reference exceeding both 15\% and $5\sigma$ over a sliding window of 31~pixels.
For both the optimal and box extractions, we first combine the individual spectra at each PA and then combine the PA spectra, using inverse-variance weighting at both stages (Figure~\ref{fig:extraction}e--g).

\subsection{Quality of the coadded spectra}\label{sec:quality}

We define a selected quality sample for emission-line measurements by applying three successive criteria to the 715 coadded Roman spectra:
\begin{enumerate}[nosep, label=\roman*.]
\item{Valid wavelength coverage over at least 50\% of the 1.00--1.90~\micron\ bandpass.}
\item{No significant local discontinuities in the continuum.}
\item{At least one emission-line candidate.}
\end{enumerate}
We impose no magnitude or continuum S/N threshold, since quasars with faint continua can still exhibit prominent emission lines. We also retain wavelengths flagged for possible contamination or disagreement between PAs.

For the first criterion, we require valid measurements with a positive local continuum over at least 50\% of the 1.00--1.90~\micron\ bandpass. A valid pixel must have at least one contributing exposure, a finite flux density, and a finite, positive uncertainty. This criterion retains 671 quasars.
We then reject spectra with large continuum discontinuities, which can arise from residual contamination where the set of contributing exposures changes. 
After masking emission lines with \zsys\ and normalizing each spectrum to a power-law continuum, we compare the mean fluxes of adjacent bin pairs. We reject spectra with a local jump exceeding 30\% of the continuum by more than $3\sigma$, leaving 571 quasars.
Lastly, we search for emission lines near the wavelengths predicted by the DESI systemic redshift. We require at least one feature whose mean flux density exceeds the local continuum by at least six times the propagated uncertainty in the difference.
The selected quality sample comprises 446 of the 715 quasars (62.4\%, Table~\ref{tab:sample} and Figure~\ref{fig:sample}). The median continuum S/N per 9.1~\AA\ pixel is 5.1 for the full sample and 8.1 for the selected quality sample.

\subsection{Spectral fitting}\label{sec:fitting}

\begin{deluxetable}{lrlc}
\tabletypesize{\footnotesize}
\tablewidth{\columnwidth}
\setlength{\tabcolsep}{4pt}
\tablecaption{Line models for the Roman grism spectra\label{tab:roman_lines}}
\tablehead{\colhead{Complex} & \colhead{Window (\AA)} & \colhead{Line} & \colhead{Model}}
\startdata
\MgII     & 2700--2900   & \MgII $\lambda2798$ & 2B + 1N \\
\hgamma   & 4000--4500   & H$\delta$, \hgamma & 1B + 1N \\
\hbeta    & 4640--5100   & \hbeta & 2B + 1N \\
          &              & \ion{He}{2} $\lambda4686$ & 1B + 1N \\
          &              & [\ion{O}{3}] $\lambda4959$, $\lambda5007$ & 1 \\
\halpha   & 6400--6800   & \halpha & 2B + 1N \\
          &              & [\ion{N}{2}] $\lambda6548$, $\lambda6583$ & 1 \\
          &              & [\ion{S}{2}] $\lambda6716$, $\lambda6731$ & 1 \\
\ion{O}{1} & 8300--8650  & \ion{O}{1} $\lambda8446$ & 1 \\
{}[\ion{S}{3}] & 8950--9750 & [\ion{S}{3}] $\lambda9069$, $\lambda9531$ & 1 \\
          &              & Pa$\epsilon$ & 1B \\
\padelta  & 9900--10250  & \padelta & 1B \\
\ion{He}{1} & 10500--11300 & \ion{He}{1} $\lambda10830$ & 1B + 1N \\
          &              & \pagamma & 1B \\
\pabeta   & 12300--13300 & \pabeta & 1B + 1N \\
          &              & [\ion{Fe}{2}] $\lambda12570$ & 1 \\
\enddata
\tablecomments{Windows are in the rest frame. The model gives the number of Gaussians per line, with B and N denoting broad and narrow components, respectively.}
\end{deluxetable}

We fit the 446 coadded Roman spectra with \texttt{PyQSOFit} \citep{PyQSOFit}, adopting the DESI systemic redshifts (\zsys) from DR1Q as fiducial values and following the DR1Q fitting procedure \citep{Wu&Shen_2026_DESI_DR1Q}, with modifications to accommodate the wavelength coverage and spectral resolution of the WFI grism.
After correcting for Galactic extinction \citep{SFD, Schlafly&Finkbeiner2011}, we shift the observed 1.00--1.90~\micron\ spectra to the rest frame using the DR1Q systemic redshifts (\zsys). For quasars at $z\geq0.3$, we model the continuum with a power law, a third-order polynomial, and UV and optical \FeII\ templates \citep{Boroson&Green1992, Vestergaard&Wilkes2001}. At $z<0.3$, where the grism primarily covers the rest-frame near-infrared, we instead fit a power law and a 1260~K blackbody \citep{Glikman_etal_2006}. We do not subtract host-galaxy light because the stellar templates used in DR1Q cover only a limited fraction of the grism bandpass at low redshift. The measured Roman continuum luminosities therefore include any host-galaxy contribution.

After subtracting the fitted continuum, we simultaneously fit the emission lines within each line complex (Table~\ref{tab:roman_lines}) and measure their peaks and integrated fluxes from the fitted profiles. 
We approximate the instrumental line-spread function (LSF) of the Roman WFI grism as a Gaussian with a constant observed-frame FWHM of 21~\AA, corresponding to the nominal two-pixel resolution element. The resolving power is $R\simeq460(\lambda/{\rm \mu m})$\footnote{\url{https://science.nasa.gov/mission/roman-space-telescope/wfi-technical/}}, giving a nearly wavelength-independent resolution of 21.7~\AA. 
We correct for instrumental broadening by subtracting the instrumental dispersion in quadrature from the fitted dispersion of each Gaussian component, while preserving its centroid and integrated flux. We then measure the intrinsic broad-line FWHM from the sum of the corrected broad components.

Single-epoch (SE) virial estimators use the broad-line width to trace the gas velocity and the continuum or line luminosity to infer the radius of the broad-line region \citep{Vestergaard+Peterson2006, Shen2013}. 
At $z\gtrsim1$, the DR1Q BH masses rely on \MgII and \CIV, whose virial estimators are calibrated against \hbeta and are subject to additional systematics, in particular for \CIV in quasars with strong outflows \citep[e.g.,][]{Shen&Liu2012, Coatman+2017, Shen2013}. 
Roman observes \hbeta and \halpha for quasars at $1\lesssim z\lesssim2.8$, and the joint sample allows a direct comparison of UV- and optical-based masses for the same quasars. At $z\lesssim0.5$, where DESI covers \hbeta and \halpha, Roman observes \pabeta and the higher-order Paschen lines, which are less affected by dust extinction \citep[e.g.,][]{Kim+2010_Pabeta_MBH, Jiang+2026_COSMOS3D_Paschen}.
We adopt the DESI masses from DR1Q and compute the Roman masses using the instrumentally corrected broad-line widths. The estimators take the form
\begin{equation}\label{eq:se_mass}
\begin{aligned}
\log_{10}\!\left(\frac{M_{\rm BH}}{M_\odot}\right)
&= a + b\log\!\left(\frac{L}{L_0}\right)\\
&\quad + c\log\!\left(\frac{\mathrm{FWHM}}{10^3\,\mathrm{km\,s^{-1}}}\right),
\end{aligned}
\end{equation}
where $L$ is either the monochromatic continuum luminosity $\lambda L_\lambda$ (for \CIV, \MgII, and \hbeta) or the integrated broad-line luminosity (for \halpha and \pabeta). Table~\ref{tab:se_mass} gives the luminosity scale $L_0$ and coefficients $a$, $b$, and $c$ for each line.
We propagate the statistical uncertainties through the line-width correction and mass calculation using 100 Monte Carlo realizations of each Roman spectrum. We take half the difference between the 84th and 16th percentiles of each distribution as the $1\sigma$ uncertainty. 

\begin{deluxetable}{lccccccrr}
\tabletypesize{\footnotesize}
\tablewidth{\columnwidth}
\setlength{\tabcolsep}{2.5pt}
\tablecaption{Single-epoch virial mass estimators\label{tab:se_mass}}
\tablehead{\colhead{Line} & \colhead{$L$} & \colhead{$L_0$} & \colhead{$a$} & \colhead{$b$} & \colhead{$c$} & \colhead{Ref.} & \colhead{$N_{\rm DESI}$} & \colhead{$N_{\rm Roman}$}}
\startdata
\CIV    & $L_{1350}$       & $10^{44}$ & 6.66  & 0.53 & 2.00 & 1 & 183 & --- \\
\MgII   & $L_{3000}$       & $10^{44}$ & 6.74  & 0.62 & 2.00 & 2 & 320 & 38 \\
\hbeta  & $L_{5100}$       & $10^{44}$ & 6.91  & 0.50 & 2.00 & 1 & 87 & 281 \\
\halpha & $L_{\rm H\alpha}$ & $10^{42}$ & 6.301 & 0.55 & 2.06 & 3 & 37 & 261 \\
\pabeta & $L_{\rm Pa\beta}$ & $10^{42}$ & 7.13  & 0.48 & 2.00 & 4 & --- & 25
\enddata
\tablecomments{For each calibration, $N_{\rm DESI}$ and $N_{\rm Roman}$ count distinct quasars in the 446-object sample with a mass estimate from DR1Q or Roman, respectively. DESI \halpha masses are computed from the DR1Q broad-line widths and luminosities. Roman counts include all available estimates, including fits flagged for review. A dash indicates that we do not use that calibration for the survey. A quasar may contribute to several rows. Luminosities are in $\mathrm{erg\,s^{-1}}$. Numerical subscripts give the rest wavelength in \AA\ at which we measure $\lambda L_\lambda$. References: (1) \citet{Vestergaard+Peterson2006}, (2) \citet{Shen_etal_2011}, (3) \citet{GreeneHo_2005_Ha_MBH}, (4) \citet{Kim+2010_Pabeta_MBH}.}
\end{deluxetable}

\section{Results}\label{sec:results}

\subsection{Validating Roman grism spectra with DESI}\label{sec:redshift}

\subsubsection{Comparison of the spectra}\label{sec:spectra}

\begin{figure*}
\centering
\includegraphics[width=\linewidth]{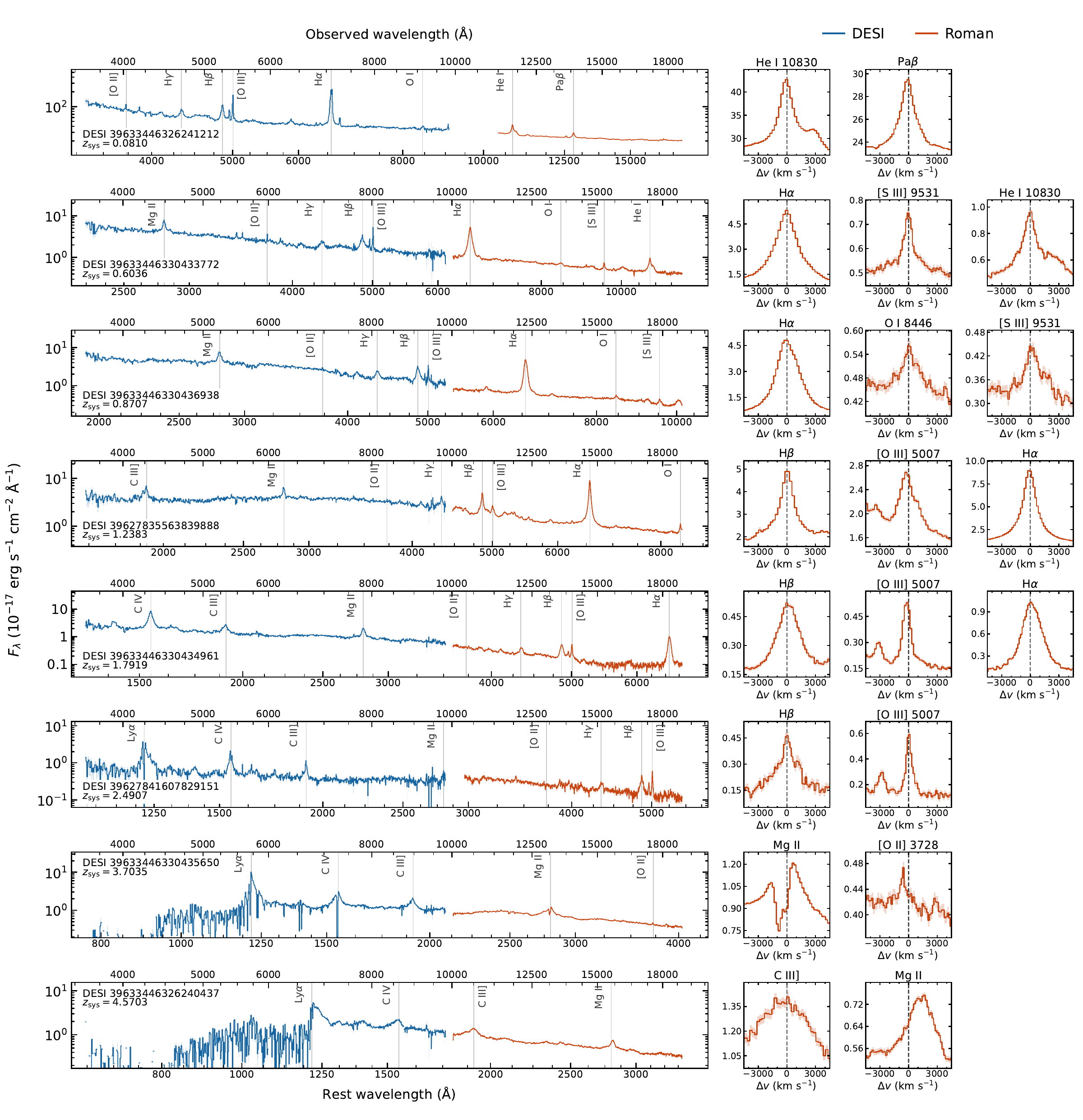}
\caption{DESI (blue) and coadded Roman grism (orange) spectra of eight quasars from the selected quality sample (Section~\ref{sec:quality}), ordered by increasing DR1Q systemic redshift (\zsys). 
The left panels show observed flux densities as a function of observed wavelength (top axis) and rest-frame wavelength (bottom axis). We bin the DESI spectra in groups of 10 pixels and show the Roman spectra at the native coadd sampling. 
The right panels show zoom-ins of selected lines in the Roman spectra.}
\label{fig:examples}
\end{figure*}

Figure~\ref{fig:examples} shows the DESI and Roman spectra of eight quasars, together with selected Roman emission lines in velocity space. 
Despite differences in observing epoch and aperture, the Roman near-infrared continua generally follow the trends seen at the red end of the DESI spectra, with no relative rescaling of the flux densities. The prominent emission lines in both spectra also generally align with their laboratory wavelengths in the DR1Q rest frame. In particular, where Roman covers both the Balmer lines and \OIII, their peaks lie close to the wavelengths predicted by the DR1Q systemic redshift.

\subsubsection{DESI redshifts tested with Roman emission lines}\label{sec:zsys}

\begin{figure}
\centering
\includegraphics[width=\linewidth]{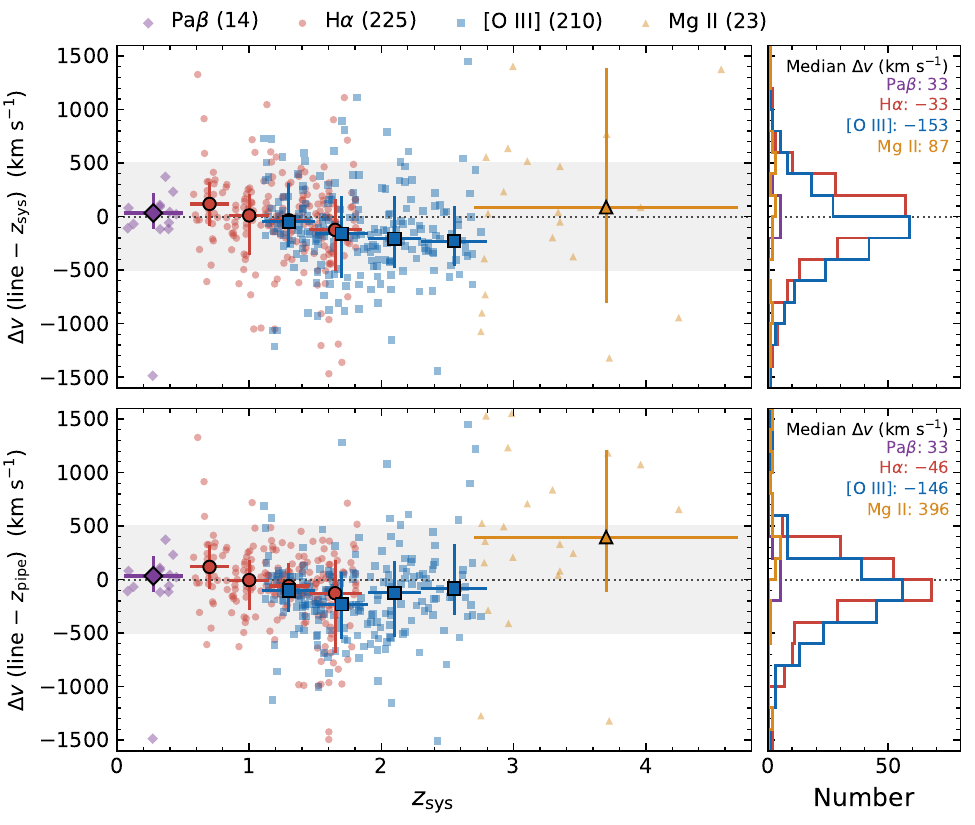}
\caption{Velocity offsets of Roman emission-line peaks from the DR1Q systemic redshifts (\zsys, top) and the DESI pipeline redshifts ($z_{\rm pipe}$, bottom) for lines with S/N above 5. The number of quasars for each line is given in the legend. 
Symbols with black edges show the median offset in each redshift bin, with horizontal bars marking the bin width and vertical bars the 16th to 84th percentiles. The gray band marks offsets within 500~\kms. The right panels show the offset distributions and the median for each line.}
\label{fig:zsys}
\end{figure}

We use the Roman emission lines to test the DESI redshifts. For this comparison, we start from all 715 quasars because our quality selection relies on detecting lines near \zsys. Depending on redshift, we search for \pabeta, \halpha, \OIII, or \MgII\ within a window centered midway between \zsys\ and the DESI pipeline redshift ($z_{\rm pipe}$), avoiding preference for either reference. 
We retain lines with S/N above 5 and measure their redshifts from the peaks of the full \texttt{PyQSOFit} profiles, following the approach used in the SDSS DR16 and DESI DR1 catalogs \citep{Wu&Shen2022, Wu&Shen_2026_DESI_DR1Q}. This yields 472 line measurements for 376 quasars at $0.08<z<4.6$ (Figure~\ref{fig:zsys}).

Both DESI redshift estimates agree well with the Roman measurements up to $z\sim2.8$. Using \OIII\ where available and \halpha otherwise gives one measurement per quasar for 340 objects. For both estimates, 79\% agree with the Roman peak to within 500~\kms. The fractions within 1000~\kms\ are 95\% for \zsys\ and 94\% for $z_{\rm pipe}$.
Below $z=1$, DESI covers narrow emission lines and host-galaxy features that provide reliable systemic redshifts, and DR1Q retains the pipeline values. The Roman \pabeta\ and \halpha peaks, which primarily trace the broad-line region (BLR), agree well with these reference redshifts. 

At $1<z<2.7$, \zsys\ and $z_{\rm pipe}$ perform comparably, with 76\% and 77\% of the 280 quasars within 500~\kms\ of the Roman lines, respectively. This similarity is expected over most of this range because DESI covers \MgII, which has a small average velocity shift, up to $z\approx2.5$. At $2<z<2.7$, where the UV lines contribute more to the redshifts, we expect \zsys\ to be more reliable than $z_{\rm pipe}$ because it corrects for their average velocity shifts. However, the Roman lines have a larger median offset from \zsys\ ($-181\pm45$~\kms) than from $z_{\rm pipe}$ ($-66\pm48$~\kms), with similar scatter (313 and 334~\kms). This does not necessarily favor $z_{\rm pipe}$, because the Roman lines may themselves be blueshifted. \OIII\ outflows alone are unlikely to explain the offset, since \halpha shows a similar shift at $z\approx1.7$, where both lines are available. The offset is also comparable to the uncertainty in the Roman wavelength zero point.

At $z\gtrsim2.5$, \MgII\ moves beyond the DESI wavelength coverage, and \zsys\ relies mainly on \CIII, \CIV, and \SiIV. These high-ionization lines can be substantially blueshifted by BLR outflows, with large object-to-object variations \citep{Richards+2011, Shen_etal_2016b}. DR1Q corrects for their average velocity shifts, but residual differences among individual quasars remain. Together with the broad and sometimes absorbed \MgII\ profiles, these differences likely contribute to the large 817~\kms\ scatter between \zsys\ and the Roman \MgII\ peaks. For the 23 quasars at $z>2.7$ with Roman \MgII\ measurements, the median offset is smaller for \zsys\ than for $z_{\rm pipe}$ (87 versus 396~\kms), consistent with improved DR1Q velocity corrections. However, the small sample and complex \MgII\ profiles prevent a definitive assessment of the relative accuracy of the two redshift estimates. 

\subsubsection{Redshifts from Roman-only spectra}\label{sec:zlines}

\begin{figure}
\centering
\includegraphics[width=\columnwidth]{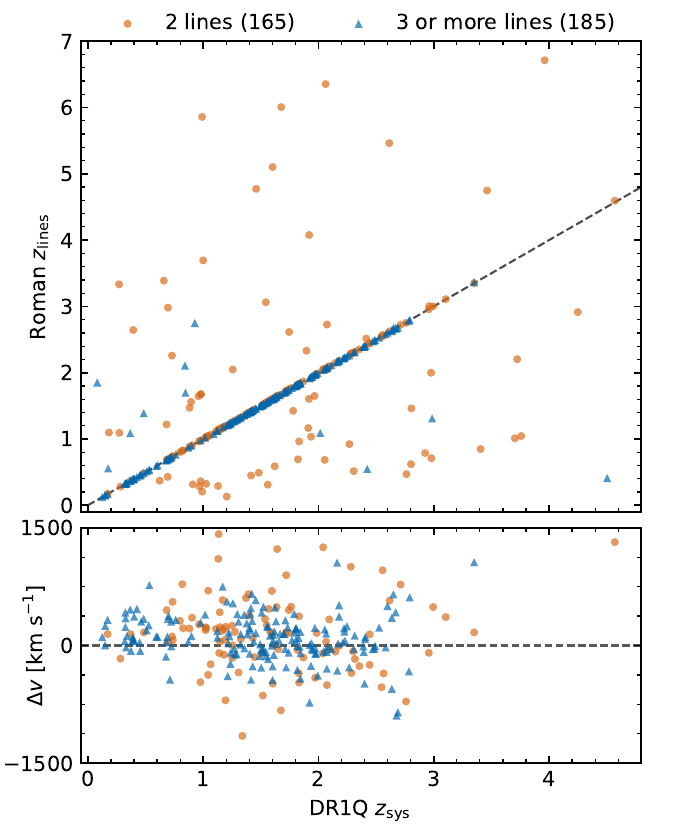}
\caption{Roman emission-line redshifts compared with DR1Q systemic redshifts, grouped by the number of lines assigned from the Roman spectrum alone. The lower panel shows the velocity differences ($\Delta v=c(z_{\rm lines}-z_{\rm sys})/(1+z_{\rm sys})$) for those within 1500~\kms.}
\label{fig:roman_lines}
\end{figure}

We also assess how reliably Roman spectra alone can recover quasar redshifts without prior DESI information. 
For each of the 446 quasars in the selected quality sample, we smooth each remaining spectrum with Gaussian kernels of $\sigma=1.5$, 4, and 9 pixels to account for different emission-line widths, and identify candidate peaks with S/N$\geq5$ above the local continuum at any of these scales.
For each peak, we test 18 possible line identifications and use the redshift implied by each identification to predict the wavelengths of other emission lines. We require at least two distinct lines to fall within 1500~\kms\ of their predicted positions. Candidate solutions are ranked by peak strength and wavelength agreement, with penalties for strong predicted lines absent from the usable spectrum. We adopt the highest-ranked solution as the Roman line-based redshift, $z_{\rm lines}$. Six spectra have fewer than 100 usable pixels, and another 90 yield no qualifying line pair, leaving 350 quasars with Roman redshift estimates (Figure~\ref{fig:roman_lines}).

Among the 350 with Roman redshifts, 272 (78\%) have $z_{\rm lines}$ within 1500~\kms\ of \zsys, with a median velocity difference of $110$~\kms. The agreement is 93\% (172 of 185) for solutions based on three or more lines, but only 61\% (100 of 165) for those based on two, because the wavelength ratio of two lines can match more than one line pair. 
For two-line solutions, \zsys\ is the more reliable redshift. Of the 65 that disagree with \zsys, 33 have an \OIII\ or \halpha line with S/N above 10 in the window searched around the DESI redshifts, and in 31 of these the line lies within 1000~\kms\ of \zsys. These disagreements therefore mostly reflect misidentified lines in the Roman-only search rather than errors in \zsys.

\subsection{C IV blueshift and the Eigenvector 1 sequence}\label{sec:civ_ev1}

At $1.5\lesssim z\lesssim2.8$, DESI and Roman provide complementary rest-frame UV and optical spectra of the same quasars, covering \CIV with DESI and \hbeta and \OIII\ with Roman. This overlap allows us to investigate whether the \CIV blueshift, a tracer of BLR outflows \citep{Richards+2011}, is connected to optical emission-line properties, and whether SE BH masses derived from \CIV agree with those based on \hbeta. 
These questions are linked through accretion state, which is associated with both the optical EV1 sequence and the strength of BLR outflows. In particular, stronger \FeII\ relative to \hbeta generally accompanies weaker \OIII\ emission \citep{Boroson&Green1992, Sulentic_etal_2000, Shen&Ho2014}, while larger \CIV blueshifts are also associated with stronger outflows and higher accretion rates \citep{Richards+2011, Sulentic+2017_EV1}. Moreover, nonvirial motions in the \CIV-emitting gas can bias SE BH-mass estimates, particularly in quasars with large blueshifts \citep[e.g.,][]{Shen&Liu2012, Coatman+2017}.

\begin{figure}
\centering
\includegraphics[width=\columnwidth]{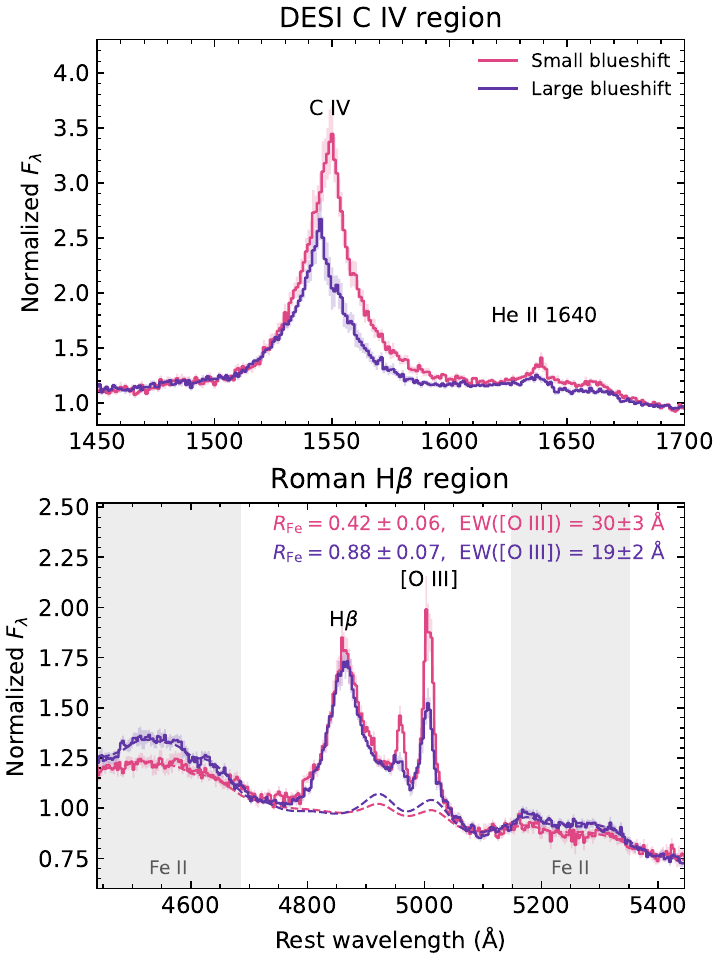}
\caption{Median DESI (top) and Roman (bottom) spectra of 104 quasars split into two groups of 52 by \CIV blueshift. The median blueshifts are 150~\kms\ for the small-blueshift group (pink) and 793~\kms\ for the large-blueshift group (purple). Dashed curves show the fitted continuum plus \FeII emission. Gray bands mark the main \FeII\ features.}
\label{fig:civ_oiii}
\end{figure}

To retain quasars with weak optical emission lines, we start from all 715 Roman coadds without imposing a Roman emission-line detection threshold. We measure the \CIV blueshift using the DESI DR1Q line peak relative to \zsys. Within $1.45<z<2.9$, 268 quasars have a \CIV flux S/N above five and a peak velocity uncertainty below 500~\kms. Of these, 124 have a Roman continuum S/N above two per pixel and more than 80\% wavelength coverage over 4750--5120~\AA\ after masking flagged pixels. We further exclude broad absorption line quasars and objects with \CIV FWHM below 1500~\kms, leaving 104 quasars.
We divide the sample at the median \CIV blueshift of 405~\kms\ and construct continuum-normalized median spectra for the two groups, each containing 52 quasars (Figure~\ref{fig:civ_oiii}). We define $R_{\rm Fe}$ as the ratio of the \FeII\ EW over 4434--4684~\AA\ to the broad \hbeta EW. We measure the \FeII\ emission by fitting the rest-frame 4440--5450~\AA\ region, allowing the \FeII\ template width to vary. 
The large-blueshift group ($0.88\pm0.07$) has about twice the $R_{\rm Fe}$ of the small-blueshift group ($0.42\pm0.06$), while the broad \hbeta EW remains similar.  The \OIII\ EW decreases from $30\pm3$ to $19\pm2$~\AA, consistent with the trend reported by \citet{Coatman+2019_CIV_OIII}.

\begin{figure}
\centering
\includegraphics[width=\columnwidth]{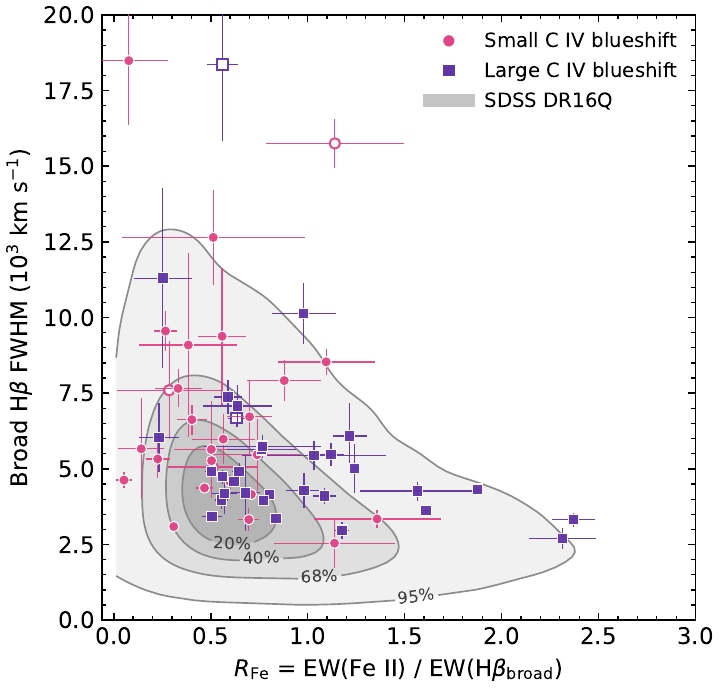}
\caption{Broad \hbeta FWHM versus \FeII\ strength for 59 Roman quasars with small (pink circles) and large (purple squares) \CIV blueshifts. Filled symbols mark quasars in the selected quality sample of 446. Labeled contours give the percentage of SDSS DR16Q quasars at $z<0.8$ enclosed \citep{Wu&Shen2022}. }
\label{fig:ev1}
\end{figure}

Figure~\ref{fig:ev1} places the individual quasars on the optical EV1 plane. We measure $R_{\rm Fe}$ using the same spectral decomposition as for the composite spectra. We retain 59 quasars with broad \hbeta flux S/N$\geq3$, fractional FWHM uncertainty below one third, and $R_{\rm Fe}$ uncertainty below 0.5. The large-blueshift group has a higher median $R_{\rm Fe}$ than the small-blueshift group (0.77 versus 0.51) and narrower broad \hbeta (median FWHM of 4660 versus 5660~\kms).
The sample follows the trends that define the EV1 sequence at low redshift. $R_{\rm Fe}$ is anticorrelated with both the \OIII\ EW (Spearman $\rho=-0.51$, $p=3\times10^{-5}$) and the broad \hbeta\ FWHM ($\rho=-0.39$, $p=0.002$). Both trends remain after controlling for bolometric luminosity ($\rho=-0.39$ and $-0.28$, with $p=0.002$ and 0.03, respectively).
The strong increase in $R_{\rm Fe}$ with \CIV blueshift suggests a connection between high-ionization BLR outflows and the physical conditions of the low-ionization BLR. This trend persists in 36 pairs matched within 0.15~dex in \Lbol\ and 0.25 in redshift, indicating that it is not driven solely by differences in luminosity or redshift.
These differences place the large-blueshift quasars toward the high-$R_{\rm Fe}$ and somewhat narrower \hbeta end of the EV1 sequence, which is commonly associated with higher accretion rates \citep{Boroson&Green1992, Shen&Ho2014}. 
At high accretion rates, quasars may develop stronger BLR winds, while shielding and changes in the ionizing continuum alter the radiation incident on the low-ionization gas \citep{Wang2014, WuQ+2026_slim}, favoring stronger \FeII\ emission relative to \hbeta. The weaker \OIII\ emission in the large-blueshift sample becomes less significant after luminosity matching, making its connection to the BLR outflow less certain \citep{Coatman+2019_CIV_OIII}. These results suggest that \CIV blueshift and optical \FeII strength trace related aspects of quasar diversity, although the underlying roles of accretion state, BLR structure, and orientation remain to be disentangled.

\subsection{Single-epoch black-hole masses}\label{sec:mass}

\begin{figure}
\centering
\includegraphics[width=\linewidth]{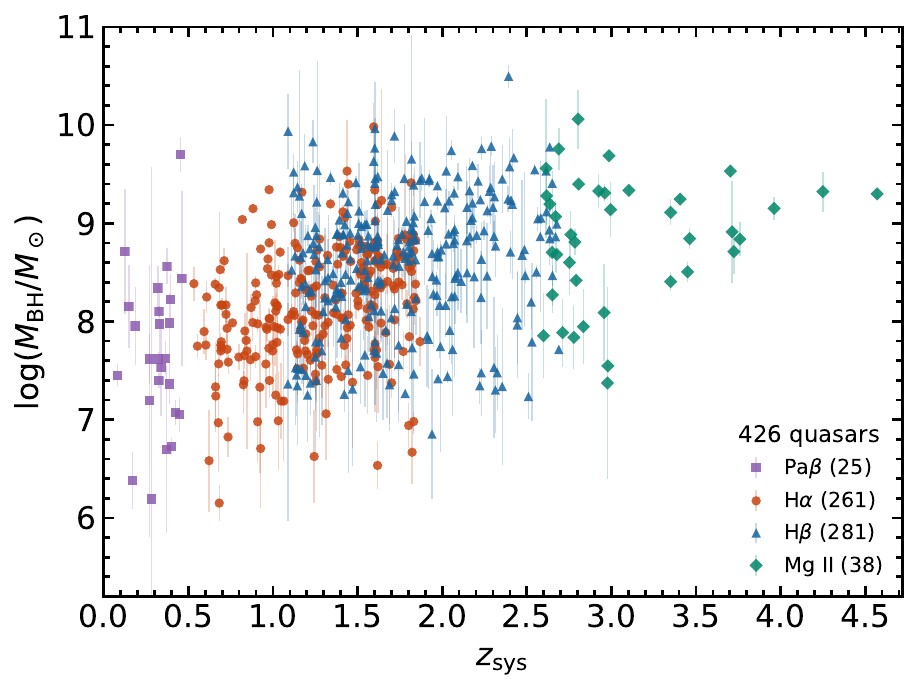}
\caption{Roman single-epoch BH mass estimates versus DR1Q systemic redshift for 426 of the 446 quasars in the selected quality sample. Each point represents an individual emission-line mass estimate.}
\label{fig:mass}
\end{figure}

We obtain 605 SE \Mbh\ estimates for 426 of the 446 quasars in the selected quality sample, as shown in Figure~\ref{fig:mass}. We adopt the virial calibrations listed in Table~\ref{tab:se_mass} and exclude two \halpha estimates below $10^5~\msun$.
The available mass estimator changes with redshift according to the Roman grism wavelength coverage. At $z\lesssim0.5$, we use \pabeta, followed by \halpha at $0.5\lesssim z\lesssim1.8$ and \hbeta at $1\lesssim z\lesssim2.8$. At higher redshifts, \MgII\ extends the measurements to $z\sim4.5$. Of the 426 quasars with Roman mass estimates, 423 also have an adopted DR1Q mass.

\begin{figure*}
\centering
\includegraphics[width=\textwidth]{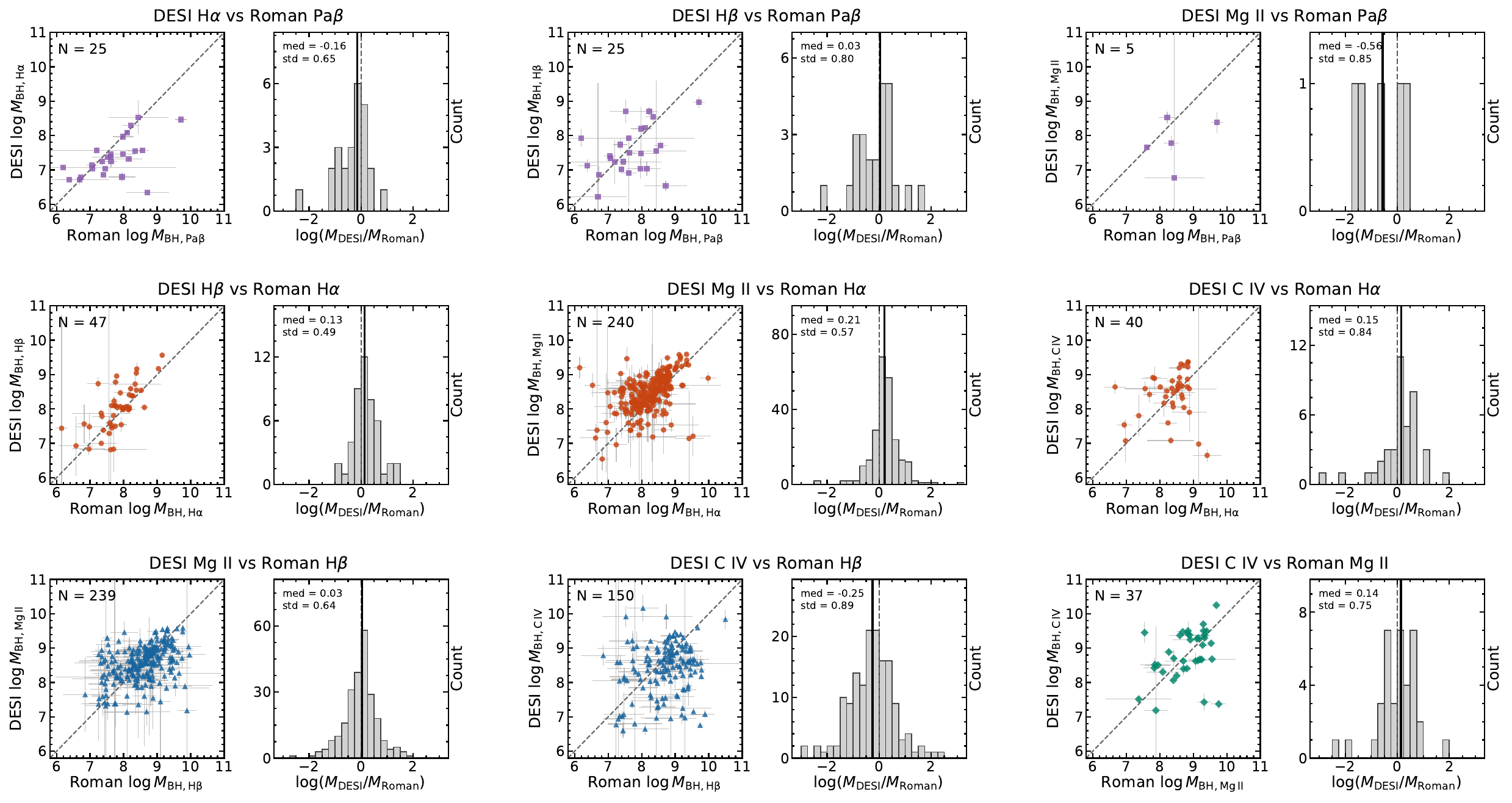}
\caption{Single-epoch BH masses for all nine DESI--Roman line pairs. For each pair, the left panel compares DESI and Roman masses in $\log_{10}(M_{\rm BH}/M_\odot)$, with measurement uncertainties shown as error bars. Colors and symbols identify the Roman line as in Figure~\ref{fig:mass}. The right panel shows the distribution of the logarithmic mass ratio. Dashed lines indicate equal masses and solid vertical lines mark the medians. A quasar may contribute to more than one panel pair.}
\label{fig:mass_pairs}
\end{figure*}

To examine how the agreement depends on the emission lines used, we compare all available DESI and Roman mass estimates for each quasar (Figure~\ref{fig:mass_pairs}). The 423 quasars contribute 808 pairwise comparisons across nine line combinations. We define the mass offset as $\Delta\log M=\log_{10}(M_{\rm DESI}/M_{\rm Roman})$. The median offsets fall within $\pm0.26$ dex for eight of the nine combinations, although the object-to-object scatter remains substantial, ranging from 0.49 to 0.89 dex. The two largest subsamples compare DESI \MgII\ masses with Roman \hbeta and \halpha masses, yielding median offsets of 0.03 and 0.21 dex for 239 and 240 quasars, respectively.

At low redshift, DESI covers both broad H$\beta$ and H$\alpha$ for all 25 quasars with Pa$\beta$ mass estimates using the calibration of Table~\ref{tab:se_mass}.
The median offsets are 0.03~dex for DESI \hbeta and $-0.16$~dex for DESI \halpha, with scatters of 0.80 and 0.65~dex, respectively. Only five of these quasars have a DESI \MgII\ mass. 
Several weak \pabeta\ lines have poorly constrained widths. For the nine quasars with reliable \pabeta\ profiles, the scatter decreases to 0.27~dex against \hbeta and 0.23~dex against \halpha. 
Fixing the luminosity and line-width exponents ($b=0.48$ and $c=2.00$), we fit the \pabeta\ zero point $a$ and obtain $a=7.20\pm0.11$ using H$\beta$ and $L_{5100}$ and $a=6.96\pm0.09$ using H$\alpha$. Both zero points agree within $2\sigma$ with $a=7.13$ from \citet{Kim+2010_Pabeta_MBH}. We therefore retain their calibration and defer a joint fit of the zero point and slopes to a larger sample with well-measured Pa$\beta$ profiles.

At high redshift ($z\gtrsim2$), \CIV is commonly used to estimate virial BH masses from optical spectra because \MgII\ and the Balmer lines have shifted into the near-infrared \citep{Vestergaard2002, Vestergaard+Peterson2006, Coatman+2017}. 
However, nonvirial motions associated with BLR outflows can broaden \CIV and bias SE BH masses, particularly in quasars with large blueshifts \citep{Shen&Liu2012, Coatman+2016, Coatman+2017}. Roman offers a direct comparison using broad \hbeta widths and the continuum luminosity at 5100~\AA\ (Table~\ref{tab:se_mass}).
The three mass comparisons involving DESI \CIV show substantial scatter of 0.75--0.89~dex (Figure~\ref{fig:mass_pairs}). The largest scatter occurs for \CIV versus \hbeta, with a median offset of $-0.25$~dex. The two estimates differ by more than a factor of ten for 38 of 150 quasars (25\%). This disagreement likely reflects both nonvirial contributions to \CIV and uncertainties in the Roman \hbeta widths. 
The limited grism resolution ($R\approx475$--900) complicates the decomposition of broad and narrow \hbeta and blended \FeII\ emission, introducing additional uncertainty into the Roman-based masses.
Higher-resolution spectroscopy and improved line-profile modeling, together with empirical corrections based on \CIV blueshift, will help disentangle these effects and improve the consistency of UV- and optical-based mass estimates.

\subsection{Host-galaxy contributions to the spectra}\label{sec:host}

The Roman Level~4 imaging catalogs classify 231 of the 446 quasars in the selected quality sample (51.8\%) as extended. The fraction decreases from 92/104 (88.5\%) at $z<1$ to 119/224 (53.1\%) at $1\leq z<2$ and 20/118 (16.9\%) at $z\geq2$. The detectability of extended emission depends on the contrast between the nucleus and the host, the angular size of the galaxy, and the rest-frame wavelength sampled by the imaging filter. The decline in the resolved fraction therefore does not by itself imply evolution in the relative luminosities of quasars and their hosts.

\begin{figure*}
\centering
\includegraphics[width=\linewidth]{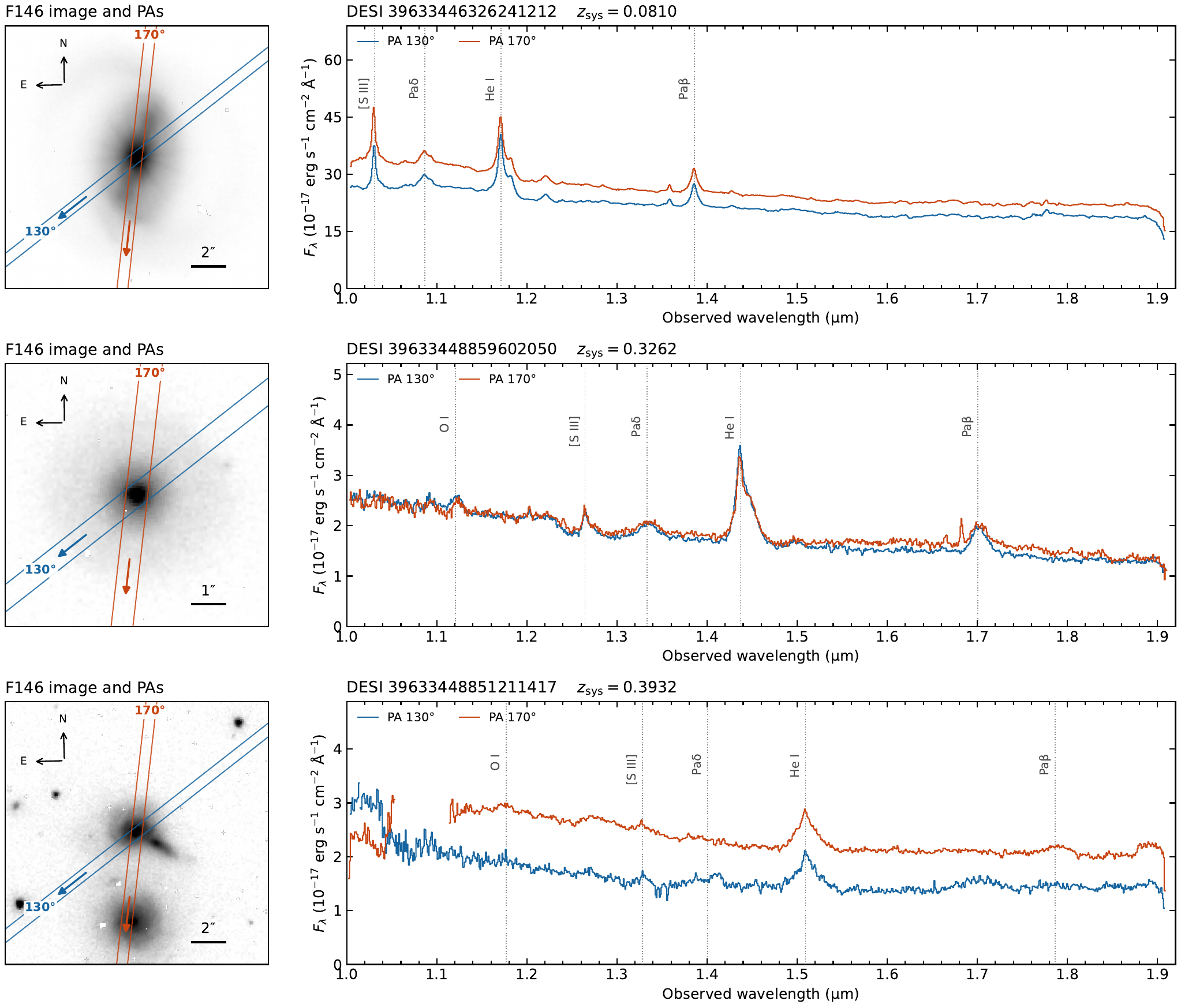}
\caption{Roman F146 images (left) and grism spectra (right) of three extended quasars. The top and bottom images span $16\arcsec\times16\arcsec$, and the middle image spans $8\arcsec\times8\arcsec$. Paired lines outline a reference aperture extending three grism pixels ($0.33\arcsec$) on either side of the dispersion axis. Arrows point toward increasing wavelength. The colors match the spectra coadded separately at each WFI $+Y$ PA, rounded to the nearest $10^\circ$. We show the box extractions without rescaling and omit pixels flagged for spectral overlap or background problems in each PA coadd. Dotted lines mark the expected positions of selected emission lines at \zsys.}
\label{fig:host_pa}
\end{figure*}

For an extended source, rotating the dispersion axis changes the fraction of the host galaxy sampled by the fixed-width extraction aperture. Figure~\ref{fig:host_pa} compares the spectra at individual PAs for three extended quasars. For the quasar at $z=0.326$, the two spectra agree closely over most of the bandpass despite a $45.5^\circ$ difference in dispersion direction. At $z=0.081$ and $0.393$, the flux density is systematically higher at PA~$170^\circ$ than at PA~$130^\circ$ over most of the bandpass. For all three quasars, the two PAs were observed 45~days apart, so intrinsic variability could also contribute to the difference. In the bottom panel, a nearby source lies nearly along the dispersion direction at PA~$170^\circ$, making residual contamination an additional concern.

\subsection{Comparison with Roman photometry}\label{sec:photometry}

\begin{figure}
\centering
\includegraphics[width=\linewidth]{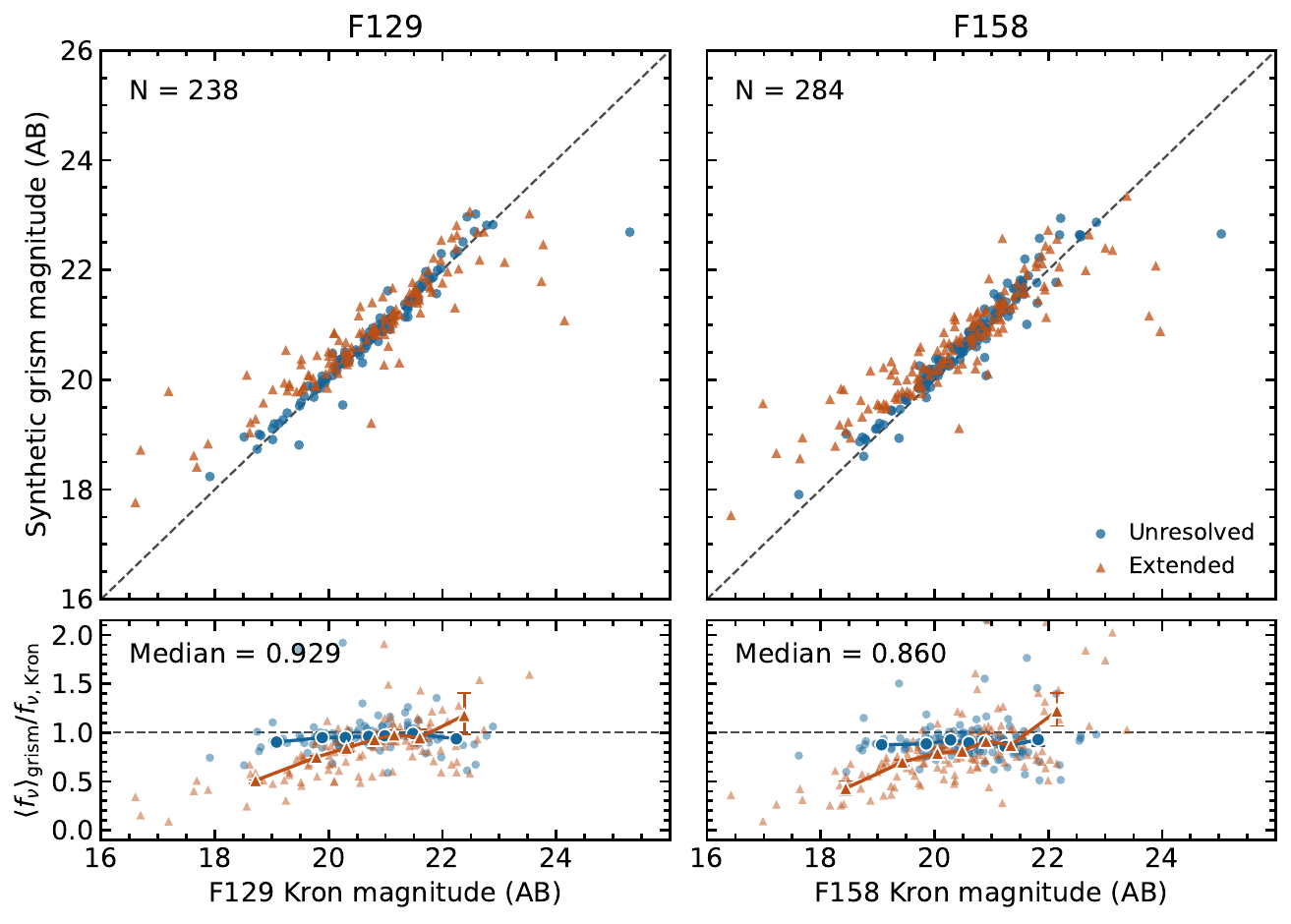}
\caption{Comparison of Roman grism spectra with imaging in F129 (left) and F158 (right). The upper panels compare synthetic and Kron AB magnitudes. The lower panels show the grism-to-imaging flux density ratio versus Kron magnitude. Each panel includes all quasars with imaging and complete spectral coverage in that filter. Blue circles denote unresolved sources and orange triangles denote extended sources. Lines connect the medians in seven equal-population magnitude bins per class. Vertical bars span the 16th to 84th percentiles of the median ratio from bootstrap resamples within each bin. }
\label{fig:photometry}
\end{figure}

We compare the flux normalization of the coadded Roman grism spectra with the Roman Level~4 Kron photometry in F129 and F158 (Figure~\ref{fig:photometry}). Both filters fall within the grism bandpass, allowing us to synthesize photometry directly from the spectra without extrapolation. 
Among the 446 selected quasars, 329 have imaging counterparts within $0\farcs5$ of the DESI position in at least one filter. We use the nearest counterpart in each band. For each filter, we further require finite flux densities and positive, finite uncertainties in all spectral bins where the filter has nonzero response. This leaves 302 quasars, with 239 in F129, 284 in F158, and 221 in both. The sample includes 147 unresolved and 155 extended sources. We retain pixels flagged for possible contamination or disagreement between position angles.
For each filter, we calculate the photon-weighted mean flux density as
\begin{equation}
\langle f_\nu\rangle =
\frac{\int f_\lambda(\lambda)\,\lambda A(\lambda)\,d\lambda}
     {c\int A(\lambda)\,d\lambda/\lambda},
\end{equation}
where $A(\lambda)$ is the filter effective area and $c$ is the speed of light. We use the mean WFI effective area curve across the 18 detectors\footnote{\url{https://science.nasa.gov/mission/roman-space-telescope/wfi-technical/}}. We convert the resulting flux densities to AB magnitudes and define the grism-to-imaging flux ratio as $r=\langle f_\nu\rangle/f_{\nu,\mathrm{Kron}}$, where $f_{\nu,\mathrm{Kron}}$ is derived from the imaging magnitude. 
The median flux ratios are 0.93 in F129 and 0.86 in F158. For the 220 quasars with positive fluxes in both bands, we also calculate the average of the two ratios for each object. The median of these averages is 0.90, with a 16th--84th percentile range of 0.69--1.05. The median ratio $r_{\rm F129}/r_{\rm F158}$ is 1.06, indicating a modest wavelength dependence in the relative flux calibration.

The comparison also depends on source morphology and extraction method. For unresolved quasars, the adopted optimal extraction gives median ratios of 0.95 in F129 and 0.90 in F158. Applying box extraction to the same objects increases these values to 1.05 and 1.00, respectively, indicating that the extraction method alone can shift the flux scale by about 10\%. 
For extended sources, the adopted box extraction gives lower median ratios of 0.88 and 0.77. The discrepancy is larger for extended sources brighter than 20~AB~mag, for which the median ratios decrease to 0.58 in F129 and 0.61 in F158. This deficit likely reflects the different spatial coverage of the two measurements, as a fixed spectral extraction aperture can miss host-galaxy light included in the Kron photometry. Residual spectral contamination and variability between the imaging and grism observations may also contribute to the scatter.

We do not rescale the grism spectra to match the imaging photometry here. Although imaging information can affect which exposures are retained when too few uncontaminated measurements are available during coaddition, using only comparison bands other than the one being tested changes the median flux ratios by less than 0.01. The dependence on source morphology and extraction method argues against applying a single flux correction to the entire sample. We will investigate whether wavelength-dependent aperture corrections can account for the differences in flux ratios across source morphologies and extraction methods in future work.

\section{Discussion}\label{sec:discussion}

\subsection{Implications for Roman grism spectroscopy}

This first sample, although limited to commissioning data, illustrates both the potential and the main difficulties of quasar science with Roman slitless spectroscopy.

Spectral overlap can affect individual lines even in spectra that pass all three cuts. Across the 715 coadds, 25.8\% of valid pixels in the 1.00--1.90~\micron\ bandpass carry an overlap or background flag in every contributing exposure. This fraction falls to 16.8\% in the selected quality sample. These flags indicate potential contamination but do not quantify the flux bias. A change in PA shifts neighboring spectra relative to the quasar trace. Of the 446 selected quasars, 212 have spectra at two PAs and 111 at three. When two PAs disagree, a third can help identify which measurement is affected, provided that the same neighbor does not contaminate multiple orientations. For quasars observed at only one PA, modeling the dispersed light of nearby sources is particularly important.

Registration with field stars corrects relative shifts between exposures, but the residual uncertainty of 10~\AA\ in the absolute wavelength scale corresponds to 300~\kms\ at 1.0~\micron\ and 160~\kms\ at 1.9~\micron. A common wavelength shift largely cancels when comparing nearby lines such as \hbeta and \OIII in the same spectrum. Spatially extended line emission can broaden a slitless spectrum by an amount that depends on the projected source size along the dispersion direction. An extended stellar continuum need not imply a spatially resolved broad-line region. Applying a single size correction derived from the broadband image to all line components could therefore bias the broad-line widths used in Section~\ref{sec:mass}.

\subsection{Future work}

The planned HLWAS will substantially expand the Roman--DESI quasar sample. Its grism footprint overlaps approximately 790--930~deg$^2$ of the DR1Q footprint and includes $\sim$138k DR1Q targets, with a median exposure time of 1522~s. For $\sim$59k of these quasars, both \halpha and \hbeta fall within the Roman grism bandpass, allowing systematic comparisons of Roman rest-optical and DESI rest-UV/optical measurements. These observations will enable tests of DESI systemic redshifts and UV-based SE masses using independent rest-optical diagnostics at cosmic noon.

Our current work is a pilot study focused on relatively bright, spectroscopically confirmed quasars, demonstrating the potential of combining Roman near-infrared spectroscopy with existing optical survey data. The same approach can be extended to broader and fainter populations, including emission-line galaxies \citep{Wang_etal_2022_Roman} and candidate little red dot (LRD) analogs \citep[e.g.,][]{Matthee+2024_LRD, Ding+2026_DESI_LRD_analog}, for which the combined wavelength coverage offers additional constraints on emission-line properties and AGN activity. 
For the latter, Roman Paschen lines combined with DESI Balmer lines can constrain dust attenuation and help characterize their unusual spectra \citep[][Pan et al., in prep., Reeves et al., in prep.]{Liu+2026_RomanXYZ_LRD}. Looking further ahead, repeat spectroscopy with Euclid/NISP \citep{Euclid_Mellier_2025} will allow us to investigate emission-line variability, while SDSS-V and 4MOST \citep{Kollmeier_etal_2026_SDSSV, deJong_etal_2019_4MOST} will extend the optical spectroscopic comparison beyond the DESI footprint.

\section{Summary}\label{sec:summary}

We have presented 1.0--1.9~\micron\ slitless grism spectra of 715 DESI DR1 quasars observed during Roman commissioning. We used Roman imaging to predict and model overlapping spectra, registered the wavelength scale with field stars independently of the DESI redshifts, and combined the exposures of each quasar within and across position angles. Combining DESI and Roman spectra covers the rest-frame ultraviolet-to-near-infrared emission of the same quasars. Our main findings are as follows:

\begin{itemize}

\item We select 446 of the 715 quasars (62.4\%) with sufficient wavelength coverage, no large continuum discontinuities, and at least one emission-line candidate. We impose no magnitude or continuum S/N threshold, but the line criterion uses the DESI redshift and therefore favors quasars with prominent lines (Section~\ref{sec:quality}).

\item The Roman and DESI spectra are generally consistent (e.g., Figure~\ref{fig:examples}). Roman emission lines also support the DR1Q systemic redshifts out to $z\approx2.8$. Using \OIII\ or \halpha, 79\% of 340 quasars agree within 500~\kms\ and 95\% within 1000~\kms, with the DESI pipeline redshifts performing comparably well. Without a DESI redshift prior, Roman line patterns recover the redshifts of 272 of the 446 selected quasars (61\%) to within 1500~\kms. Among the 350 quasars with a Roman-only redshift, the success rate is 93\% for solutions based on three or more lines, but only 61\% for those based on two (Section~\ref{sec:redshift}).

\item Quasars with larger \CIV\ blueshifts show stronger optical \FeII\ emission relative to \hbeta. $R_{\rm Fe}$ nearly doubles between the small- and large-blueshift composites ($0.42\pm0.06$ versus $0.88\pm0.07$), with the difference persisting after matching in luminosity and redshift. The large-blueshift composite also shows weaker \OIII\ emission, although this difference becomes less significant after matching. $R_{\rm Fe}$ anticorrelates with both \OIII\ EW and broad \hbeta\ FWHM in 59 quasars at $z\sim2$, reproducing the optical EV1 trends seen at low redshift. These results connect high-ionization BLR outflows to the optical EV1 sequence, possibly through their shared dependence on accretion state (Section~\ref{sec:civ_ev1}).

\item Roman and DESI single-epoch BH masses agree well on average, with a median offset of only 0.06~dex for 423 quasars, but individual estimates scatter by 0.71~dex. The scatter is larger (0.89~dex) between \CIV and \hbeta masses, which differ by more than a factor of ten for 38 of 150 quasars. Nonvirial motions in the \CIV-emitting gas and the difficulty of separating broad and narrow \hbeta at the grism resolution likely both contribute. At low redshift, \pabeta\ masses are broadly consistent with those from the Balmer lines, but a larger sample is required to calibrate the \pabeta\ estimator (Section~\ref{sec:mass}).

\item The Roman imaging catalogs classify 231 of the 446 quasars (51.8\%) as extended. For these sources, spectra at different position angles sample different parts of the host galaxy and offer a potential probe of extended host emission, provided that variability and residual contamination can be excluded. Multiple position angles are also our main safeguard against overlapping spectra (Sections~\ref{sec:host} and \ref{sec:discussion}).
\end{itemize}

This pilot study shows that Roman grism spectra can be combined directly with existing optical spectroscopy to study the rest-frame optical properties of quasars at cosmic noon. The HLWAS will extend this comparison to $\sim$138k DR1Q quasars, including $\sim$59k with both \halpha and \hbeta in the grism bandpass. This sample will let us test how the reliability of \CIV-based masses depends on outflow strength and apply the same approach to fainter and broader populations.

We will release the extracted and coadded spectra in a GitHub repository\footnote{\url{https://github.com/QiaoyaWu/ROman_Slitless_Spec_Extraction}}.

\begin{acknowledgments}

This work is partially supported by NSF grant AST-2509424.

This work is based on observations made with the NASA Nancy Grace Roman Space Telescope. The data were obtained from the Mikulski Archive for Space Telescopes at the Space Telescope Science Institute, which is operated by the Association of Universities for Research in Astronomy, Inc., under NASA contract NAS5-26555 for Roman.  

This research used data obtained with the Dark Energy Spectroscopic Instrument (DESI). DESI construction and operations is managed by the Lawrence Berkeley National Laboratory. This material is based upon work supported by the U.S. Department of Energy, Office of Science, Office of High-Energy Physics, under Contract No. DE–AC02–05CH11231, and by the National Energy Research Scientific Computing Center, a DOE Office of Science User Facility under the same contract. Additional support for DESI was provided by the U.S. National Science Foundation (NSF), Division of Astronomical Sciences, under Contract No. AST-0950945 to the NSF’s National Optical-Infrared Astronomy Research Laboratory; the Science and Technology Facilities Council of the United Kingdom; the Gordon and Betty Moore Foundation; the Heising-Simons Foundation; the French Alternative Energies and Atomic Energy Commission (CEA); the National Council of Humanities, Science and Technology of Mexico (CONAHCYT); the Ministry of Science and Innovation of Spain (MICINN), and by the DESI Member Institutions: www.desi.lbl.gov/collaborating-institutions. The DESI collaboration is honored to be permitted to conduct scientific research on I’oligam Du’ag (Kitt Peak), a mountain with particular significance to the Tohono O’odham Nation. Any opinions, findings, and conclusions or recommendations expressed in this material are those of the author(s) and do not necessarily reflect the views of the U.S. National Science Foundation, the U.S. Department of Energy, or any of the listed funding agencies.
This research uses services or data provided by the SPectra Analysis and Retrievable Catalog Lab (SPARCL) and the Astro Data Lab, which are both part of the Community Science and Data Center (CSDC) program at NSF National Optical-Infrared Astronomy Research Laboratory. NOIRLab is operated by the Association of Universities for Research in Astronomy (AURA), Inc. under a cooperative agreement with the National Science Foundation.
 
We used Claude Opus 5.5 (Anthropic) and GPT 6.0 and 6.3 (OpenAI) to adapt and run data reduction software, develop and test analysis code, and draft and edit portions of the manuscript.
The authors have reviewed and verified the AI-generated content presented in this paper.

\end{acknowledgments}

\bibliography{refs}
\bibliographystyle{aasjournalv7}

\end{document}